\documentclass[letterpaper, 10 pt, conference]{ieeeconf}

\IEEEoverridecommandlockouts

\usepackage{amsmath}
\usepackage{amssymb}
\usepackage{graphicx}
\usepackage{booktabs}
\usepackage{hyperref}
\usepackage{multirow}
\usepackage{dblfloatfix}
\usepackage{tikz}
\usetikzlibrary{arrows.meta, positioning}

\title{\LARGE \bf
Capacity and Architecture in Quantum-Generated Linear Classifiers:
An Image Classification Study
}

\author{
Rishi Koushik Reddy Thippireddy and Aswath Babu H%
\thanks{Indian Institute of Information Technology Dharwad, India.\newline
rishikoushik18@gmail.com, aswath@iiitdwd.ac.in}%
}

\newcommand{\ket}[1]{\left| #1 \right\rangle}

\begin{document}

\maketitle
\thispagestyle{empty}
\pagestyle{empty}

\begin{abstract}
Expectation-value quantum classifiers form a broad class of supervised
quantum machine learning models in which predictions are obtained from
observables measured on parameterized quantum states. When expressed in
a fixed operator basis, these models are equivalent to linear classifiers
in an induced feature space, with weights determined by quantum expectation
values. Within this setting, the empirical role of architectural design
choices remains insufficiently understood.

We study how circuit architecture influences performance in
quantum-generated linear classifiers for image classification.
Classical images are mapped to Pauli feature representations and
weight matrices are generated by variational quantum circuits.
A full factorial design evaluates five factors: feature representation,
circuit capacity (number of circuits~$K$), depth, ansatz family, and
initialisation. Additive and interaction effects are quantified using
analysis of variance on MNIST and Fashion-MNIST.

Results show that capacity contributes primarily through additive
logarithmic scaling, while circuit geometry and initialisation determine
interaction structure. Feature representation has limited standalone
impact but modulates architectural sensitivity. These findings provide
a systematic empirical characterisation of architectural behaviour in
quantum-generated linear classifiers.
\end{abstract}


\section{Introduction}

Variational quantum circuits (VQCs) have emerged as a leading paradigm
for near-term quantum machine learning, enabling parameterized quantum
models trained via classical
optimization~\cite{Cerezo2021,Benedetti2019}. In supervised settings,
these models commonly produce predictions as expectation values of
observables under parameterized quantum states. A key theoretical
result establishes that when data are encoded into the quantum state,
such models are equivalent to linear classifiers in an induced feature
space~\cite{Schuld2020,Schuld2021}, with further connections to kernel
methods, classical perceptrons, and surrogate
models~\cite{Mingard2024,Schreiber2023,Gyurik2023}.

An analogous linear perspective applies when the roles are reversed:
placing data in the observable and circuit parameters in the state ---
the \emph{flipped} or \emph{shadow} framework~\cite{Jerbi2024}.
In this formulation, the circuit output
$\langle\psi_\theta|H(x)|\psi_\theta\rangle$ can be rewritten as
$w_\theta^\top \phi(x)$ by expanding $H(x)$ in the Pauli
basis~\cite{Jerbi2024} --- identifying the expectation values as a
weight vector $w_\theta \in \mathbb{R}^{4^n}$. We make this explicit
by constructing an ensemble of $K$ independently parameterized circuits,
yielding a weight matrix $W \in \mathbb{R}^{K \times 4^n}$ and a
classifier $f(x) = W\phi(x) + b$ linear in $\phi(x)$.
Hamiltonian-based classifiers~\cite{HamiltonianPaper} are a recent
instance of this framework with a different input-to-observable
mapping targeting logarithmic qubit complexity.

The entire pipeline is linear end-to-end --- an inherent property of
the formulation. Because all models remain linear in the same
feature space, architectural choices affect which weight vectors
are reachable rather than changing the functional form of the
classifier. Performance differences between configurations are
therefore consistent with differences in reachable weight manifolds.
Understanding these contributions
empirically can inform more principled circuit design choices in
future work.

We study this setting on MNIST and Fashion-MNIST, mapping images
to Pauli feature representations, generating weight matrices using
variational circuits, and conducting a controlled multi-seed factorial
sweep over five factors --- feature representation, ensemble size~$K$,
circuit depth, ansatz family, and initialisation --- with ANOVA to
decompose main and interaction effects.

We ask three empirical questions: \emph{what drives performance, how
do architectural factors interact, and do effects replicate across
datasets?} The results show: $K$ dominates additively with logarithmic
scaling; ansatz and depth govern interaction structure with effects
that compress as $K$ grows; initialisation sensitivity is ansatz-specific
and can reverse sign; and feature representation produces an
ansatz-dependent reversal invisible in the main effects.

The main findings are:
\begin{itemize}
\item \textbf{Capacity dominates additively.} Ensemble size~$K$
  accounts for the largest share of variance ($\eta_p^2{=}0.926$,
  MNIST), with accuracy scaling approximately as $\log_2 K$
  ($R^2{=}0.742$ vs.\ $0.498$ linear).
\item \textbf{Architecture determines interaction structure.}
  Ansatz and depth interact significantly with~$K$: their effects
  compress as~$K$ grows, indicating architecture matters most under
  low-capacity constraints.
\item \textbf{SE structural advantage is $K$-dependent.}
  Parameter-count-matched analysis shows SE outperforms BE and Random
  at low~$K$ in ways consistent with structural differences, but the
  advantage is largely parametric at high~$K$.
\item \textbf{Qualitative reversals in initialisation and representation.}
  BE uniquely prefers zero initialisation while all others prefer random;
  BE favours flatten features while SE and random families favour Pauli.
  Both reversals are consistent across datasets and invisible in main
  effects alone.
\end{itemize}

\section{Background}

\subsection{Expectation-Value Formulations of Supervised Quantum
Classifiers}

In the standard data-in-state formulation, the output state is
$|\psi_\theta(x)\rangle = U(x;\theta)|0\rangle^n$, where the unitary
$U(x;\theta)$ encodes both data~$x$ and trainable parameters~$\theta$
into the state. Measuring a fixed observable~$O$
gives~\cite{Schuld2020}:
\begin{equation}
f(x) = \langle \psi_\theta(x) \mid O \mid \psi_\theta(x) \rangle.
\label{eq:data_in_state}
\end{equation}

In the flipped formulation~\cite{Jerbi2024}, the roles are reversed:
the state $|\psi_\theta\rangle$ carries only trainable parameters,
while data enter through a Hermitian observable~$H(x)$:
\begin{equation}
f(x) = \langle \psi_\theta \mid H(x) \mid \psi_\theta \rangle.
\label{eq:data_in_observable}
\end{equation}

Expanding $H(x)$ in the $n$-qubit Pauli basis
$\mathcal{P}_n = \{I,X,Y,Z\}^{\otimes n}$,
\begin{equation}
H(x) = \sum_{j=0}^{4^n-1} \alpha_j(x)\, P_j,
\label{eq:pauli_expansion}
\end{equation}
and substituting into Eq.~\eqref{eq:data_in_observable} gives
\begin{subequations}
\label{eq:linear_form}
\begin{align}
f(x) &= \phi(x)^\top w_\theta, \quad \text{where} \\
\phi(x) &:= \bigl(\alpha_0(x),\, \dots,\, \alpha_{4^n-1}(x)\bigr)^\top, \\
w_\theta &:= \bigl(\langle\psi_\theta|P_0|\psi_\theta\rangle,\,\dots,\,
              \langle\psi_\theta|P_{4^n-1}|\psi_\theta\rangle\bigr)^\top.
\end{align}
\end{subequations}
The flipped classifier is thus a linear model in the Pauli feature
vector~$\phi(x)$, with the circuit acting as a weight generator.

\subsection{Connection to Flipped Classifiers and Structural
Constraints}

Jerbi et al.~\cite{Jerbi2024} establish the flipped framework formally
and study its theoretical properties. The Hamiltonian classifier
of~\cite{HamiltonianPaper} is a recent instantiation using a different
input-to-observable mapping for logarithmic qubit efficiency. Our model
uses Pauli feature extraction directly: $\phi(x)$ is the coefficient
vector of~$H(x)$, and the circuit generates~$w_\theta$ as a vector of
Pauli expectation values.

Because $w_\theta$ is generated from expectation values of a
valid quantum state, it is constrained to a structured subset
of $\mathbb{R}^{4^n}$ rather than spanning the full space; which linear functions
are reachable depends on ansatz, depth, and
initialisation~\cite{Sim2019}. This is the
architectural sensitivity we characterise empirically here.

\section{Methodology}\label{sec:methodology}

\begin{figure*}[t]
\centering
\includegraphics[width=\textwidth]{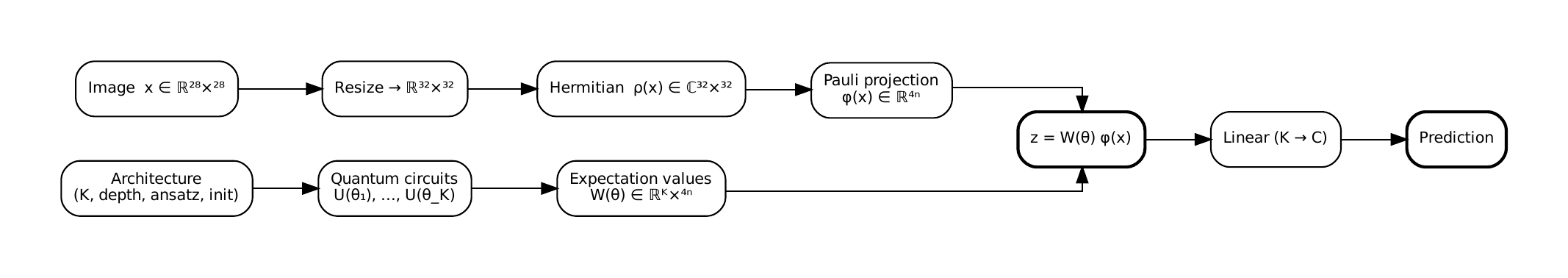}
\caption{Hybrid quantum--classical pipeline. Images are mapped to
Pauli features; $K$ variational circuits generate weight vectors that
are stacked into $W$; a linear head produces class logits.}
\label{fig:pipeline}
\end{figure*}

We study a hybrid quantum--classical image classification pipeline in
which classical images are mapped to Pauli feature representations and
weight matrices are generated by variational quantum circuits, yielding
a quantum-generated linear classifier. Because the entire pipeline is
linear in the feature representation, architectural choices affect only
which weight vectors are reachable --- not the functional form of the
model. Classical linear baselines evaluated on the same features allow
capacity and architectural effects to be isolated independently of
feature representation. Figure~\ref{fig:pipeline} illustrates the
pipeline.

\subsection{Feature Representations}

Each image $X \in \mathbb{R}^{2^n \times 2^n}$ is mapped to the
complex Hermitian operator
$H(x) = (X{+}X^\top)/2 + i(X{-}X^\top)/2$, constructed to be
compatible with Pauli expansion. The $n$-qubit Pauli operators
$\mathcal{P}_n = \{I,X,Y,Z\}^{\otimes n}$ form an orthonormal basis
for the space of Hermitian operators under the Hilbert--Schmidt inner
product. Projecting $H(x)$ onto this basis via
$\phi_j(x) = \mathrm{Tr}(H(x)P_j)$ yields the feature vector
$\phi(x) \in \mathbb{R}^{4^n}$ with coordinates aligned to Pauli
operators. Alternatively, flattened pixel vectors of the same
dimension~$4^n$ are used as a non-Pauli comparison representation.

\subsection{Quantum-Generated Linear Weights}

For circuit~$k$, the weight vector $w^{(k)} \in \mathbb{R}^{4^n}$ is
defined by Pauli expectation values of the parameterized output state:
\begin{equation}
w^{(k)}_j = \langle \psi(\theta_k) | P_j | \psi(\theta_k) \rangle,
\quad \ket{\psi(\theta_k)} = U(\theta_k)\ket{\psi_0}.
\end{equation}
$K$ independently parameterized circuits yield
$W \in \mathbb{R}^{K \times 4^n}$; the classifier computes
$z = W\phi(x) + b$, which is linear in $\phi(x)$. Parameters
$\theta_k$ are optimized by gradient descent via PennyLane adjoint
differentiation. This is the flipped classifier framework
of~\cite{Jerbi2024}: $f(x) = \langle\psi_\theta|H(x)|\psi_\theta\rangle$
with Pauli-expanded $H(x)$, where the circuit generates the weight
vector rather than encoding data.

\subsection{Hybrid Classification}

The intermediate representation $z = W\phi(x) + b \in \mathbb{R}^K$
is passed to a linear head $\text{Linear}(K, C)$ with $C{=}10$ output
classes. No nonlinear activations are applied; the full model is linear
in~$\phi(x)$. Circuit parameters~$\theta_k$ are initialised per the
chosen condition (zero, random-fixed, random-indep); the model is
trained end-to-end with Adam~\cite{Kingma2014} using PennyLane adjoint
differentiation.

\section{Experimental Setup}

This section specifies the datasets, model variants, factorial design,
and training protocol used to evaluate the proposed pipeline.
All configurations are trained under identical optimisation budgets
to ensure that observed performance differences reflect structural
and capacity-related factors rather than differences in training
effort or compute.

\subsection{Datasets and Preprocessing}

We evaluate all models on MNIST~\cite{LeCun1998} and
Fashion-MNIST~\cite{Xiao2017} in the standard 10-class setting.
Labels are one-hot encoded. The number of qubits is fixed at $n{=}5$;
images are resized from $28{\times}28$ to $32{\times}32$ using bilinear
interpolation (\texttt{torchvision.transforms.Resize}) to match the
$2^n{\times}2^n$ requirement, giving $4^5{=}1024$ features consistent
with the flattened pixel representation. Feature extraction uses either
flattened pixel vectors or Pauli-based features
(Section~\ref{sec:methodology}); all feature vectors are
$\ell_2$-normalised prior to training. The original 60,000 training
images are split into 80\% training and 20\% validation; the standard
10,000-image test set is used for final evaluation.

\subsection{Model Variants}

\subsubsection{Quantum-Generated Linear Classifiers}
We evaluate four ansatz families implemented as
PennyLane~\cite{Bergholm2018} layer templates:

\begin{itemize}
\item \textbf{Random (Rnd):} \texttt{RandomLayers} with a single
  connectivity pattern shared across all $K$ circuits; each circuit
  has the same gate layout but independently trained parameters.
\item \textbf{Random-Indep (Rnd-I):} \texttt{RandomLayers} with an
  independently drawn connectivity pattern per circuit, isolating the
  effect of intra-ensemble architectural diversity.
\item \textbf{Basic Entangling (BE):} \texttt{BasicEntanglerLayers};
  single-qubit rotations followed by a fixed CNOT ring.
  1 trainable parameter per qubit per layer.
\item \textbf{Strongly Entangling (SE):} \texttt{StronglyEntanglingLayers};
  parameterized rotations with structured multi-qubit entanglement.
  3 trainable parameters per qubit per layer.
\end{itemize}

Circuit depth controls the number of repeated layers. The initial
state $\ket{\psi_0^{(k)}}$ is drawn from three conditions:
(1)~\emph{zero}: $\ket{0}^n$;
(2)~\emph{random-fixed}: one randomly generated state shared across
epochs;
(3)~\emph{random-indep}: an independently generated state per circuit.
These are examined in the per-$K$ analysis
(Section~\ref{sec:perk}).

\subsubsection{Classical Baselines}

\begin{itemize}
\item \textbf{Single linear layer:}
  $\phi(x) \rightarrow \text{Linear}(4^n, C)$
\item \textbf{Two-layer linear model:}
  $\phi(x) \rightarrow \text{Linear}(4^n, K) \rightarrow
  \text{Linear}(K, C)$
\end{itemize}

No nonlinear activations are used. The two-layer model replicates the
$K$-dimensional bottleneck without quantum constraints.

\subsection{Factorial Design}

We perform a full factorial sweep over:
\begin{itemize}
\item Representation: \{flatten, pauli\}
\item Number of circuits ($K$): \{2, 4, 8, 16, 32\}
\item Circuit depth: SE at \{1,3,5,7\}; BE/Rnd/Rnd-I at
  \{1,3,5,7,9,15,21\}. SE uses fewer depths because its 3 parameters
  per qubit per layer saturate earlier; the extended range for others
  tests whether depth compensates for lower parameter density.
\item Ansatz family: \{Rnd, Rnd-I, BE, SE\}
\item Initialisation: \{zero, random-fixed, random-indep\}
\end{itemize}

This yields 750 seed-averaged configurations per dataset: SE
contributes 120 ($4{\times}5{\times}3{\times}2$); BE, Rnd, and Rnd-I
each contribute 210 ($7{\times}5{\times}3{\times}2$), totalling 750.
Each configuration is evaluated with 3 independent seeds; ANOVA is
run on seed-averaged accuracy with seed variance retained as a
stability metric.

\paragraph{Balanced ANOVA subset.}
Main and interaction effects are estimated on depths $\{1,3,5,7\}$
present in all four ansatz families ($n{=}480$ configurations),
ensuring a fully crossed design with no missing cells.

\paragraph{Parameter-matched subset.}
SE at depth~$d$ has $3d$ rotation parameters per qubit ($15d$ total
for $n{=}5$); BE and Random at depth~$d$ have $d$ per qubit ($5d$
total). SE at depth~$d$ is matched against BE/Random at depth~$3d$
for equal parameter counts.

\subsection{Training and Implementation}

All models are trained with Adam~\cite{Kingma2014}
($\text{lr}{=}5{\times}10^{-3}$, 50~epochs, batch size~64,
10~steps per epoch) under identical optimisation budgets to ensure
that observed differences reflect structural factors rather than
training effort. Each configuration is evaluated with 3 independent
seeds. Quantum components use the PennyLane \texttt{lightning.qubit}
backend with CPU execution; classical components use PyTorch.

\section{Results and Discussion}

Factorial ANOVA is applied to a balanced subset ($n{=}480$,
depths $\{1,3,5,7\}$ present in all ansatz families, Type-II SS)
to quantify additive and interaction effects. Results are reported
jointly for MNIST and Fashion-MNIST; consistency across datasets
supports generalisability of the structural findings. All 750
seed-averaged configurations are used for descriptive analyses
(depth saturation, top configs, classical comparison).

\subsection{Main Effects}

\begin{table}[!t]
\centering
\caption{One-way ANOVA ($F$, $p$, $\eta_p^2$).
Balanced subset, $n{=}480$, Type-II SS.}
\label{tab:oneway}
\begin{tabular}{lcccccc}
\toprule
& \multicolumn{3}{c}{MNIST} & \multicolumn{3}{c}{Fashion-MNIST} \\
\cmidrule(lr){2-4}\cmidrule(lr){5-7}
Factor & $F$ & $p$ & $\eta_p^2$ & $F$ & $p$ & $\eta_p^2$ \\
\midrule
$K$ & 1456 & $<$.001 & 0.926 & 1324 & $<$.001 & 0.919 \\
Depth & 219 & $<$.001 & 0.585 & 205 & $<$.001 & 0.569 \\
Ansatz & 93 & $<$.001 & 0.374 & 125 & $<$.001 & 0.446 \\
Initialisation & 14 & $<$.001 & 0.055 & 10 & $<$.001 & 0.039 \\
Representation & 1 & 0.475 & 0.001 & 0 & 0.994 & 0.000 \\
\bottomrule
\end{tabular}
\end{table}

Table~\ref{tab:oneway} shows $K$ is the dominant factor
($\eta_p^2{=}0.926$ MNIST, $0.919$ Fashion), far exceeding depth
($0.585$, $0.569$) and ansatz ($0.374$, $0.446$). Initialisation is
small but significant; representation is negligible as a main factor.

Accuracy scales approximately as $\log_2 K$ rather than linearly:
$R^2{=}0.742$ ($\log_2 K$) vs.\ $0.498$ ($K$) on MNIST
($\Delta R^2{=}0.245$; Fashion: $0.735$ vs.\ $0.519$). This holds
per representation (flatten: $R^2{=}0.772$, Pauli: $0.714$) and per
ansatz (BE: $0.946$, Rnd-I: $0.938$, Rnd: $0.915$, SE: $0.846$),
suggesting logarithmic capacity scaling may be a characteristic property of
this model class.

\subsection{Empirical Trends}

Mean accuracy increases monotonically with $K$ ($42.8$\% to $88.7$\%
MNIST) and with depth ($60.8$\% to $75.1$\%). SE leads among ansatz
families ($76.4$\% MNIST, $70.3$\% Fashion), with BE lowest ($68.8$\%,
$63.1$\%). Among initialisation conditions, Rnd-I slightly outperforms
Rnd-F which outperforms zero ($73.0$\%, $72.1$\%, $71.3$\% MNIST).
Representation shows no meaningful main-effect difference (flatten:
$72.0$\%, Pauli: $72.2$\%).

\paragraph{Capacity scaling.}
Logarithmic scaling fits substantially better than linear:
$R^2{=}0.742$ ($\log_2 K$) vs.\ $0.498$ ($K$) on MNIST
($\Delta R^2{=}0.245$; Fashion: $0.735$ vs.\ $0.519$). The fit is
consistent per-representation (flatten: $0.772$, Pauli: $0.714$) and
per-ansatz (BE: $0.946$, Rnd-I: $0.938$, Rnd: $0.915$, SE: $0.846$).

\subsection{Interaction Structure}

\begin{table}[!t]
\centering
\caption{Two-way ANOVA interactions, sorted by $\eta_p^2$
(MNIST). Bold = significant at $p{<}0.05$.}
\label{tab:twoway}
\begin{tabular}{lcccc}
\toprule
& \multicolumn{2}{c}{MNIST} & \multicolumn{2}{c}{Fashion-MNIST} \\
\cmidrule(lr){2-3}\cmidrule(lr){4-5}
Interaction & $p$ & $\eta_p^2$ & $p$ & $\eta_p^2$ \\
\midrule
Ansatz$\times$Depth & $<$.001 & \textbf{0.403} & $<$.001 & \textbf{0.300} \\
Ansatz$\times$Init & $<$.001 & \textbf{0.402} & $<$.001 & \textbf{0.367} \\
$K\times$Depth & $<$.001 & \textbf{0.276} & $<$.001 & \textbf{0.192} \\
$K\times$Ansatz & $<$.001 & \textbf{0.251} & $<$.001 & \textbf{0.323} \\
Depth$\times$Init & $<$.001 & \textbf{0.197} & $<$.001 & \textbf{0.150} \\
Ansatz$\times$Rep & $<$.001 & \textbf{0.093} & $<$.001 & \textbf{0.156} \\
$K\times$Init & \textbf{0.010} & \textbf{0.048} & \textbf{0.382} & \textbf{0.021} \\
Rep$\times$Init & 0.081 & 0.013 & 0.021 & 0.019 \\
$K\times$Rep & 0.578 & 0.007 & 0.792 & 0.004 \\
Depth$\times$Rep & 0.811 & 0.002 & 0.239 & 0.010 \\
\bottomrule
\end{tabular}
\end{table}

Table~\ref{tab:twoway} reports all pairwise interactions sorted by
effect size. Ansatz$\times$Depth ($\eta_p^2{=}0.403$) and
Ansatz$\times$Init ($0.402$) are the two dominant terms, nearly equal
in magnitude. $K$ participates significantly in interactions with depth
($0.276$) and ansatz ($0.251$), indicating non-additive dependence
between capacity and architecture.

\begin{figure*}[!t]
\centering
\includegraphics[width=0.95\textwidth]{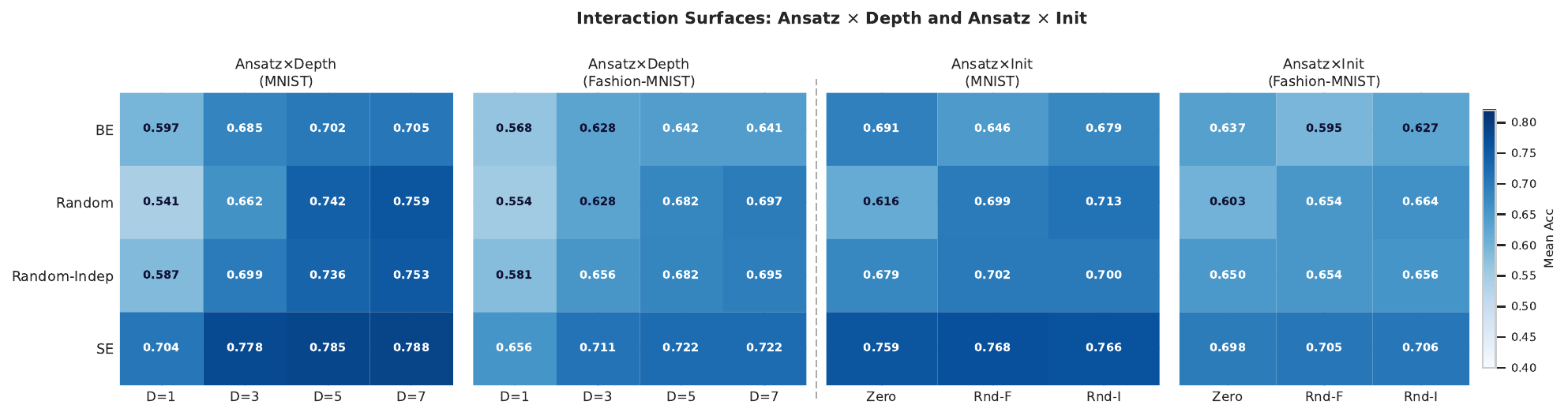}
\caption{Interaction surface heatmaps.
Left two panels: Ansatz$\times$Depth (MNIST, Fashion-MNIST).
Right two panels: Ansatz$\times$Init (MNIST, Fashion-MNIST).
Cell values show mean test accuracy averaged over remaining factors.
SE achieves highest accuracy at every combination; Random shows the
strongest zero-init sensitivity.}
\label{fig:interaction_surfaces}
\end{figure*}

Figure~\ref{fig:interaction_surfaces} shows the two dominant surfaces
as heatmaps. Non-additive structure is visible in both: SE leads at
every combination, but rankings among other families change with depth
and initialisation. Although representation has no main effect, it
interacts significantly with ansatz
($\eta_p^2{=}0.093$--$0.156$), indicating feature encoding modulates
architectural sensitivity.

\paragraph{Depth$\times$Ansatz.}
SE consistently achieves the highest accuracy at every depth.
The ranking among the remaining three families is
\emph{depth-dependent}: at depth~1, BE outperforms both Random
families; at depth~$\geq$5, Rnd overtakes Rnd-I and both
surpass BE. Of 20~($K$,~depth) cells, 17 on MNIST and 15 on
Fashion-MNIST show a ranking different from the global
SE$>$Rnd-I$>$Rnd$>$BE order, confirming genuine crossover
behaviour rather than a uniform hierarchy.

\paragraph{Depth$\times$Init.}
Init effects are strongest at shallow depth and diminish
with depth ($\eta_p^2{=}0.197$ MNIST, $0.150$ Fashion):
random init outperforms zero at D=1 ($+11.5$\,\% MNIST) but
the gap collapses at D=7 ($+0.6$\,\%). Depth compensates for
poor initialisation. BE is the exception, uniquely preferring
zero init at every depth (expanded in Section~\ref{sec:perk}).

\paragraph{Ansatz$\times$Init.}
Rnd circuits show the strongest and most $K$-dependent
init sensitivity: the advantage of random over zero init
grows from $+3.1$\,\% at $K{=}2$ to $+12.7$\,\% at $K{=}32$
(MNIST). At high $K$, zero init creates a correlated ensemble
exploring similar Pauli directions; random init provides
genuine diversity amplified by ensemble size. SE and Rnd-I
show mild, $K$-stable preference for random
($+0.4$--$+1.3$\,\%). BE uniquely reverses: it prefers zero
init at every $K$ ($+3.3$\,\% at $K{=}2$ to $+1.1$\,\% at
$K{=}32$), consistent with its fixed CNOT ring constraining
the reachable orbit subspace.

\subsection{Architecture at Fixed Capacity}\label{sec:perk}

\begin{figure}[!t]
\centering
\includegraphics[width=\columnwidth]{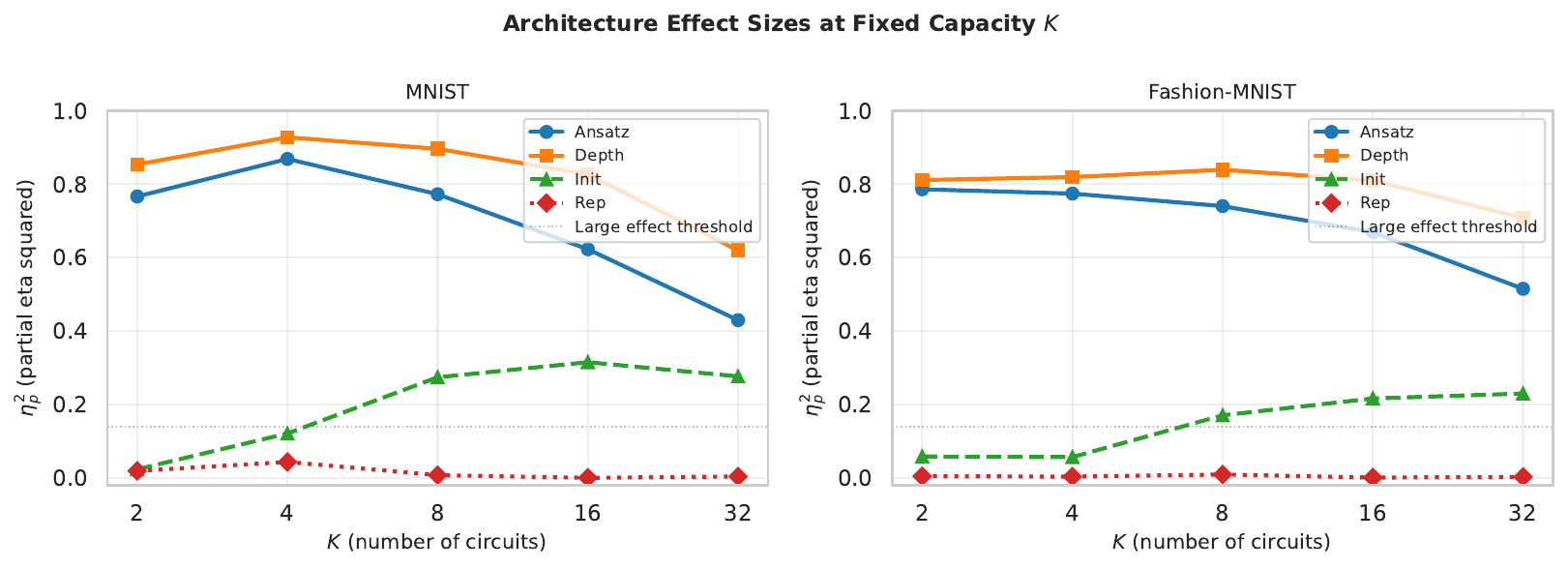}
\caption{Architecture factor $\eta_p^2$ at each fixed $K$ (standard regime). Ansatz and depth effects decrease monotonically
with $K$ ($r{=}{-}0.96$, $p{<}0.01$, MNIST). Init $\eta_p^2$
increases with $K$, reaching $0.276$ at $K{=}32$.}
\label{fig:perk}
\end{figure}

Figure~\ref{fig:perk} shows per-$K$ ANOVA $\eta_p^2$ at each fixed
capacity level. Ansatz $\eta_p^2$ decreases monotonically from $0.767$
at $K{=}2$ to $0.430$ at $K{=}32$ on MNIST (Pearson $r{=}{-}0.96$,
$p{=}0.010$; Fashion: $r{=}{-}0.999$, $p{=}0.000$): architecture
matters most when capacity is constrained. Depth $\eta_p^2$ also
decreases but remains consistently larger than ansatz. Init $\eta_p^2$
shows a counterintuitive \emph{increase} with $K$ ($0.023$ at $K{=}2$
to $0.276$ at $K{=}32$): at high $K$, zero initialisation creates a
correlated ensemble exploring similar Pauli directions, whereas random
initialisation provides genuine diversity amplified by ensemble size.

\subsection{Parameter-Matched Analysis}\label{sec:parammatched}

SE uses 3 rotation parameters per qubit per layer vs.\ 1 for BE and
Random. Matching SE at depth~$d$ against BE/Random at depth~$3d$
(equal $15d$ parameters) tests whether the SE advantage is structural
or parametric.

Table~\ref{tab:oneway_matched} compares one-way $\eta_p^2$
before and after matching. Ansatz $\eta_p^2$ \emph{increases}
($0.374{\to}0.451$ MNIST, $0.446{\to}0.605$ Fashion),
suggesting a genuine structural advantage. Depth $\eta_p^2$
increases ($0.585{\to}0.607$ MNIST): the extended depth
range for BE/Random in the matched subset adds depth
variance rather than substituting for SE's parameters.

\begin{table}[!t]
\centering
\caption{One-way $\eta_p^2$ unmatched vs.\ parameter-matched.
Ansatz increases (structural); Depth also increases (extended depth range).}
\label{tab:oneway_matched}
\begin{tabular}{lcccc}
\toprule
& \multicolumn{2}{c}{MNIST} & \multicolumn{2}{c}{Fashion-MNIST} \\
\cmidrule(lr){2-3}\cmidrule(lr){4-5}
Factor & Unmatch. & Matched & Unmatch. & Matched \\
\midrule
$K$ & 0.926 & 0.975 & 0.919 & 0.966 \\
Ansatz & 0.374 & 0.451 & 0.446 & 0.605 \\
Depth & 0.585 & 0.607 & 0.569 & 0.596 \\
Initialisation & 0.055 & 0.020 & 0.039 & 0.023 \\
Representation & 0.001 & 0.005 & 0.000 & 0.002 \\
\bottomrule
\end{tabular}
\end{table}

\begin{figure}[!t]
\centering
\includegraphics[width=\columnwidth]{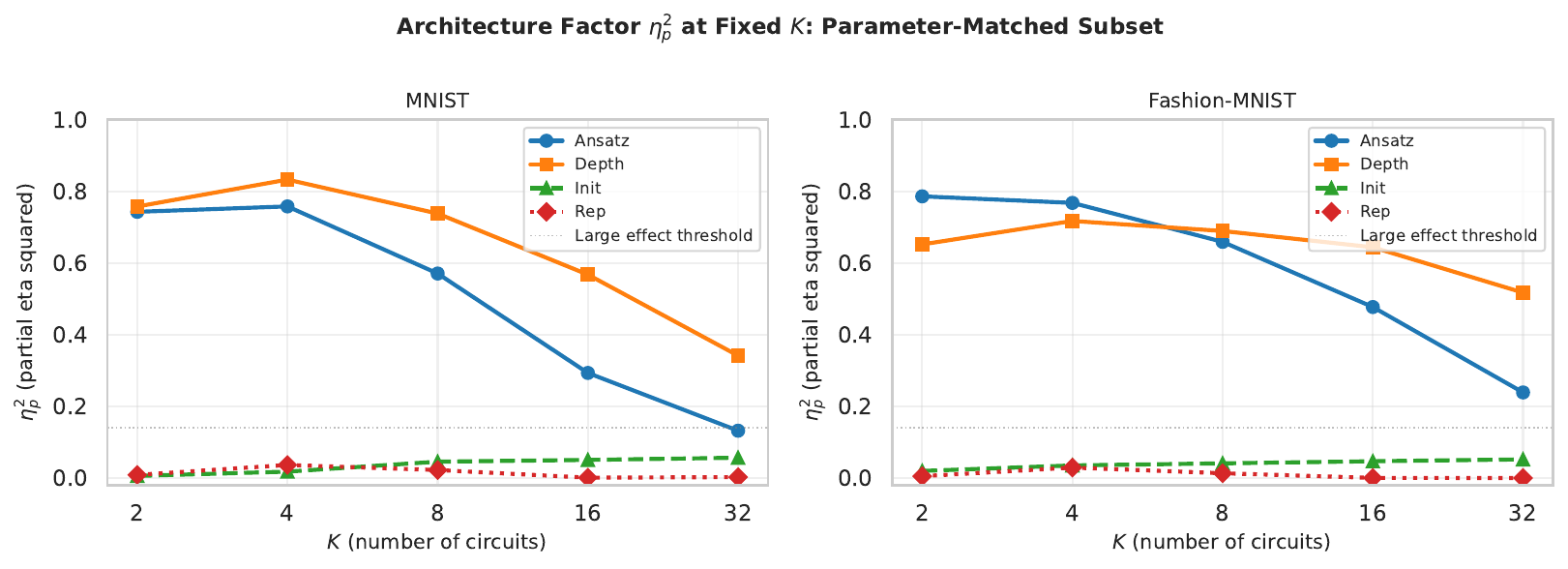}
\caption{Architecture factor $\eta_p^2$ at each fixed $K$
(parameter-matched regime). Ansatz $\eta_p^2$ remains high at
low $K$ but collapses at high $K$; init $\eta_p^2$ increases with $K$
as in the standard regime.}
\label{fig:perk_matched}
\end{figure}

Figure~\ref{fig:perk_matched} shows the per-$K$ picture in the matched
regime. At $K{=}2$, ansatz $\eta_p^2$ is nearly unchanged ($0.767$
matched vs.\ $0.743$ unmatched, MNIST): the SE advantage is structural
at low capacity. At $K{=}32$, matched $\eta_p^2$ collapses to $0.132$
vs.\ unmatched $0.430$: the advantage is largely parametric at high
capacity. SE's structural edge matters when each circuit must work hard
alone; ensemble averaging at high $K$ diminishes it.

\begin{table}[!t]
\centering
\caption{Selected two-way $\eta_p^2$: unmatched vs.\
parameter-matched. Ansatz$\times$Init shrinks most (parameter-driven);
$K{\times}$Ansatz remains substantial (not a parameter artefact).}
\label{tab:pm_interactions}
\begin{tabular}{lcccc}
\toprule
& \multicolumn{2}{c}{MNIST} & \multicolumn{2}{c}{Fashion-MNIST} \\
\cmidrule(lr){2-3}\cmidrule(lr){4-5}
Interaction & Unmatched & Matched & Unmatched & Matched \\
\midrule
Ansatz$\times$Depth & 0.403 & 0.287 & 0.300 & 0.249 \\
Ansatz$\times$Init & 0.402 & 0.171 & 0.367 & 0.199 \\
$K\times$Ansatz & 0.251 & 0.239 & 0.323 & 0.359 \\
\bottomrule
\end{tabular}
\end{table}

Table~\ref{tab:pm_interactions} shows how interactions change after
matching. Ansatz$\times$Init drops from $0.402$ to $0.171$ (MNIST):
half of Random's init sensitivity was parameter-driven.
Ansatz$\times$Depth is more robust ($0.403{\to}0.287$), suggesting
depth saturation differences have a structural component.
$K{\times}$Ansatz changes slightly ($0.251{\to}0.239$), remaining
large: the
capacity--architecture interaction is not a parameter artefact. At
equal parameter counts, Random converges to SE at high depth
(SE d=7: 78.8\% vs.\ Rnd d=21: 78.8\% MNIST) while BE remains
lower (70.6\%): random connectivity substitutes for structured
entanglement; the fixed Rotation gate choice cannot.

\subsection{Architectural Reversals}

Three qualitative reversals are invisible in main effects alone.

\paragraph{Initialisation reversal.}
BE uniquely prefers zero initialisation while all other families prefer
$+1.1$\,\% at $K{=}32$, MNIST; same direction on Fashion-MNIST;
$p{<}0.001$ Wilcoxon). Random's init sensitivity grows with $K$
($+3.1$\,\% at $K{=}2$ to $+12.7$\,\% at $K{=}32$). The likely mechanism: BE's fixed CNOT ring and single rotation axis per
qubit constrain the reachable orbit to a smaller subspace than other
families; zero initialisation keeps all circuits coherently within this
constrained region, whereas random initialisation may scatter circuits
to suboptimal regions outside it.

\paragraph{Representation reversal.}

\begin{table}[!t]
\centering
\caption{Pauli minus flatten accuracy gap per ansatz
(\%). Wilcoxon $p{<}0.001$ for all. BE uniquely favours flatten;
all others favour Pauli.}
\label{tab:rep_reversal}
\begin{tabular}{lcc}
\toprule
Ansatz & MNIST & Fashion-MNIST \\
\midrule
SE    & $+1.6$\% & $+1.3$\% \\
Rnd-I & $+1.5$\% & $+1.3$\% \\
Rnd   & $+0.8$\% & $+0.7$\% \\
BE    & $-2.4$\% & $-2.7$\% \\
\bottomrule
\end{tabular}
\end{table}

Table~\ref{tab:rep_reversal} shows the direction of the Pauli--flatten
gap is ansatz-specific. SE, Rnd-I, and Rnd favour Pauli
($+0.8$--$+1.6$\,\%); BE is hurt by Pauli ($-2.4$\,\% MNIST,
$-2.8$\,\% Fashion). Positive and negative contributions cancel,
explaining why representation appears negligible in the main effect.

\paragraph{Random vs.\ Random-Indep crossover.}
At depths 1--3, Rnd-I outperforms Rnd (MNIST: $+4.6$\,\%,
$p{=}0.005$ at $d{=}1$; $+3.6$\,\%, $p{=}0.017$ at $d{=}3$):
independent per-circuit architectures provide diversity when circuits
are shallow. At depth~5 the ordering reverses ($-0.6$\,\%,
$p{=}0.039$) and converges beyond depth~9 ($p{>}0.10$).

\subsection{Depth Saturation and Stability}

\begin{table}[!t]
\centering
\caption{Mean accuracy by ansatz and depth (\%), averaged
over $K$, init, and representation. SE saturates at depth~3; BE at
depth~7 ($p{>}0.87$ for all deeper comparisons); Rnd families do not
saturate within the measured range.}
\label{tab:depth_sat}
\begin{tabular}{lrrrrrrr}
\toprule
Ansatz & D=1 & D=3 & D=5 & D=7 & D=9 & D=15 & D=21 \\
\midrule
\multicolumn{8}{l}{\textit{MNIST (\%)}} \\
SE & 70.4 & 77.8 & 78.5 & 78.8 & --- & --- & --- \\
BE & 59.7 & 68.5 & 70.2 & 70.5 & 71.2 & 71.1 & 70.6 \\
Rnd & 54.1 & 66.2 & 74.2 & 75.9 & 77.1 & 77.9 & 78.8 \\
Rnd-I & 58.7 & 69.9 & 73.6 & 75.3 & 76.6 & 78.3 & 78.8 \\
\multicolumn{8}{l}{\textit{Fashion-MNIST (\%)}} \\
SE & 65.6 & 71.1 & 72.2 & 72.2 & --- & --- & --- \\
BE & 56.8 & 62.8 & 64.2 & 64.1 & 64.6 & 64.7 & 64.5 \\
Rnd & 55.4 & 62.8 & 68.2 & 69.7 & 70.6 & 71.7 & 72.0 \\
Rnd-I & 58.1 & 65.6 & 68.2 & 69.5 & 70.8 & 71.6 & 71.8 \\
\bottomrule
\end{tabular}
\end{table}

SE approaches saturation by depth~3 (marginal gain $d3{\to}d5$:
$+0.7$\,\% MNIST, $+0.7$\,\% Fashion). BE saturates by depth~7
with no statistically significant degradation beyond
($p{>}0.87$, all t-tests; uncorrected exploratory comparisons). Rnd and Rnd-I gain consistently through
depth~21 (last gain $d15{\to}d21$: $+0.9$\,\% and $+0.5$\,\%),
confirming they do not saturate within the measured range.
The depth gain (d=7 minus d=1 accuracy) quantifies how much each
ansatz benefits from increasing depth. Rnd benefits most at every
$K$ ($+16.4$\,\% at $K{=}2$ on MNIST), while SE benefits least
($+10.8$\,\% at $K{=}2$, declining to $+2.8$\,\% at $K{=}32$).
This explains why Rnd closes the gap with SE at high depth and
parameter counts (Section~\ref{sec:parammatched}).

\begin{table}[!t]
\centering
\caption{Mean seed std by ansatz and initialisation (\%;
lower = more stable). Quantum mean = 1.9\,\% vs.\ classical
0.5\,\% /0.03\,\%.}
\label{tab:stability}
\begin{tabular}{lcccc}
\toprule
& SE & Rnd-I & Rnd & BE \\
\midrule
\multicolumn{5}{l}{\textit{By ansatz --- mean seed std (\%)}} \\
MNIST & 1.0 & 1.4 & 3.0 & 1.7 \\
Fashion-MNIST & 1.1 & 1.4 & 2.3 & 1.7 \\
\midrule
& Zero & Rnd-F & Rnd-I \\
\multicolumn{5}{l}{\textit{By initialisation --- mean seed std (\%)}} \\
MNIST & 2.8 & 1.5 & 1.2 & \\
Fashion-MNIST & 2.3 & 1.5 & 1.3 & \\
\bottomrule
\end{tabular}
\end{table}

Quantum mean seed std is 1.9\,\% vs.\ 0.5\,\% (two-layer classical)
and 0.03\,\% (single-layer). SE is most stable (1.0\,\%), Rnd least
(3.0\,\%). Zero init has more than double the instability of random
inits (2.8\,\% vs.\ 1.2--1.5\,\%). Mean seed std decreases with $K$
(2.7\,\% at $K{=}2$ to 0.9\,\% at $K{=}32$): larger ensembles are
more reproducible, consistent with the init${\times}K$ finding.

\subsection{Top-Performing Configurations}

\begin{table}[!t]
\centering
\caption{Top-5 configurations on MNIST (seed-averaged).}
\label{tab:top_mnist}
\begin{tabular}{lllllcc}
\toprule
Rep & Ansatz & D & $K$ & Init & Mean\,(\%) & Std\,(\%) \\
\midrule
Pauli & SE & 7 & 32 & Rnd-I & 91.84 & 0.05 \\
Pauli & SE & 7 & 32 & Rnd-F & 91.81 & 0.10 \\
Pauli & SE & 7 & 32 & Zero & 91.79 & 0.11 \\
Pauli & Rnd-I & 21 & 32 & Rnd-I & 91.77 & 0.17 \\
Pauli & Rnd & 21 & 32 & Zero & 91.72 & 0.06 \\
\bottomrule
\end{tabular}
\end{table}

\begin{table}[!t]
\centering
\caption{Top-5 configurations on Fashion-MNIST
(seed-averaged).}
\label{tab:top_fashion}
\begin{tabular}{lllllcc}
\toprule
Rep & Ansatz & D & $K$ & Init & Mean\,(\%) & Std\,(\%) \\
\midrule
Pauli & SE & 7 & 32 & Rnd-F & 82.19 & 0.17 \\
Pauli & Rnd-I & 21 & 32 & Rnd-F & 82.06 & 0.28 \\
Pauli & Rnd & 21 & 32 & Rnd-F & 82.05 & 0.27 \\
Pauli & SE & 7 & 32 & Rnd-I & 82.04 & 0.16 \\
Pauli & Rnd & 21 & 32 & Rnd-I & 82.03 & 0.16 \\
\bottomrule
\end{tabular}
\end{table}

Tables~\ref{tab:top_mnist} and~\ref{tab:top_fashion} report the
top-5 configurations ranked by seed-averaged test accuracy.
All use Pauli features at $K{=}32$, consistent with the
representation$\times$ansatz finding: Pauli outperforms flatten
for SE and random families, so globally best configurations
naturally select Pauli. SE dominates
MNIST (top three configurations); on Fashion-MNIST, Rnd and Rnd-I at
depth~21 appear alongside SE at depth~7, consistent with the
parameter-matched convergence result at equal parameter counts.
Top SE seed std is 0.05--0.11\%: these are reproducible configurations,
not artefacts of lucky seed draws. The top-5 on Fashion-MNIST show
tighter clustering ($82.03$--$82.19$\%) than MNIST ($91.72$--$91.84$\%),
reflecting Fashion-MNIST's higher intrinsic difficulty.

\subsection{Classical Baseline Comparison}

\begin{table}[!t]
\centering
\resizebox{0.95\columnwidth}{!}{%
\begin{tabular}{lrrrrr}
\toprule
Model & $K{=}2$ & $K{=}4$ & $K{=}8$ & $K{=}16$ & $K{=}32$ \\
\midrule
\multicolumn{6}{l}{\textit{Flatten --- MNIST / Fashion-MNIST (\%)}} \\
Linear (1-layer) & \multicolumn{5}{c}{90.85 / 80.78} \\
Linear (2-layer) & 69.0/66.7 & 86.2/79.5 & 92.0/82.9 & 92.7/83.8 & 92.9/84.2 \\
Quantum (SE) & 48.4/54.2 & 74.5/68.1 & 86.3/74.5 & 89.9/78.7 & 91.5/81.6 \\
\midrule
\multicolumn{6}{l}{\textit{Pauli --- MNIST / Fashion-MNIST (\%)}} \\
Linear (1-layer) & \multicolumn{5}{c}{90.57 / 81.76} \\
Linear (2-layer) & 69.0/69.4 & 86.2/78.7 & 91.6/83.3 & 92.6/84.2 & 92.7/84.5 \\
Quantum (SE) & 51.2/55.5 & 76.0/70.1 & 87.2/76.0 & 90.6/79.8 & 91.8/82.2 \\
\bottomrule
\end{tabular}%
}
\caption{Capacity scaling --- SE (depth~7, random-fixed init)
vs.\ classical baselines. Mean (\%).}
\label{tab:capacity_scaling}
\end{table}

The quantum model reaches $91.8$\% at $K{=}32$ (Pauli, MNIST),
approaching the single-layer linear baseline ($90.6$\%) but trailing
the two-layer model ($92.7$\%). On Fashion-MNIST the pattern is
similar: $82.2$\% quantum vs.\ $81.8$\% single-layer and $84.5$\%
two-layer at $K{=}32$. Quantum seed std falls from $3.4$\% at $K{=}2$
to $0.2$\% at $K{=}32$, confirming high-$K$ configurations are
reproducible. The two-layer classical model has an unconstrained weight
matrix of the same dimension; quantum circuits approach this ceiling
consistent with constraints imposed by the ansatz-generated weight manifold.
The gap narrows as $K$ increases, consistent with the logarithmic
scaling and the per-$K$ compression of architectural effects.

\subsection{Structural Summary}

Across both datasets, a consistent hierarchy emerges:

\begin{itemize}
\item $K$ is the dominant factor in additive scaling ($\Delta R^2{=}0.245$ log over
  linear); architecture effects compress with $K$, mattering most at
  low capacity. $K$ interacts significantly with ansatz
  ($\eta_p^2{=}0.251$) and depth ($0.276$).
\item The two dominant interaction terms are Ansatz$\times$Depth and
  Ansatz$\times$Init ($\eta_p^2{\approx}0.40$ each), both with
  qualitative reversals: BE leads at shallow depth, Rnd leads deep;
  init effect is sign-reversed for BE; Rnd sensitivity amplifies
  with $K$.
\item Representation has no main effect but drives
  Ansatz$\times$Rep ($\eta_p^2{=}0.093$--$0.156$): BE favours
  flatten, all others favour Pauli.
\item SE structural advantage persists at low $K$ but is largely
  parametric at high $K$ (matched $\eta_p^2$ drops from $0.767$ to
  $0.132$ at $K{=}32$). Rnd connectivity compensates for SE structure
  at equal depth; BE cannot.
\end{itemize}

\section{Conclusion}

We presented a controlled multi-seed factorial study ($n{=}750$
configurations, 3 seeds) of capacity and architectural effects in
quantum-generated linear classifiers on MNIST and Fashion-MNIST.

$K$ dominates additively with logarithmic scaling ($R^2{=}0.742$
vs.\ $0.498$ linear, MNIST). Circuit geometry determines interaction
structure: Ansatz$\times$Depth and Ansatz$\times$Init are the two
dominant terms ($\eta_p^2{\approx}0.40$ each), both showing qualitative
reversals. In depth, BE leads at shallow circuits but Rnd overtakes at
depth${\geq}5$. In initialisation, BE uniquely prefers zero init while
all others prefer random; Rnd sensitivity amplifies with $K$.
Architecture effects compress with $K$, mattering most under
low-capacity constraints. Parameter-matched analysis reveals SE
structural advantage persists at low $K$ but is largely parametric at
high $K$. Feature representation drives a further reversal: BE favours
flatten, SE and random families favour Pauli.

\textbf{Limitations.} $n{=}5$ qubits, noise-free simulation, fixed
training budget. Geometric properties of reachable weight manifolds
(rank, diversity, coverage) are inferred indirectly from accuracy;
direct manifold measurements remain for future work. Extension to
larger systems, noisy hardware, and nonlinear architectures is open.

\section*{Code and Data Availability}

MNIST~\cite{LeCun1998} and Fashion-MNIST~\cite{Xiao2017} are standard
publicly available benchmarks. All experimental code, analysis scripts,
trained model configurations, ANOVA results, and figure-generation
notebooks are available at:

\begin{center}
\href{https://github.com/RishiKoushik/IEEE_QCCL_2026}{\small\texttt{github.com/RishiKoushik/IEEE\_QCCL\_2026}}
\end{center}

The repository includes the full factorial sweep pipeline, the ANOVA
analysis notebook reproducing all tables and figures, and pre-computed
results CSVs enabling reproduction without rerunning the quantum
simulations.


\end{document}